\documentclass[pdflatex,sn-mathphys-num]{sn-jnl}
\usepackage{CJKutf8}
\usepackage{booktabs}
\usepackage{array}
\usepackage{graphicx}
\usepackage{amsmath,amssymb,amsthm,mathtools,bm}
\let\orcidlogo\relax
\usepackage{orcidlink}
\usepackage{hyperref}

\hypersetup{hidelinks,bookmarksdepth=subsection}
\numberwithin{equation}{section}

\theoremstyle{thmstyleone}
\newtheorem{theorem}{Theorem}[section]
\newtheorem{proposition}[theorem]{Proposition}
\newtheorem{lemma}[theorem]{Lemma}

\theoremstyle{thmstylethree}

\theoremstyle{remark}
\newtheorem{remark}[theorem]{Remark}

\newcommand{\R}{\mathbb R}
\newcommand{\Z}{\mathbb Z}
\newcommand{\Q}{\mathbb Q}
\newcommand{\C}{\mathbb C}
\newcommand{\T}{\mathbb T}
\newcommand{\RP}{\mathbb{RP}}
\newcommand{\tr}{\operatorname{tr}}
\newcommand{\diag}{\operatorname{diag}}

\newcommand{\norm}[1]{\left\lVert#1\right\rVert}

\newcommand{\rinf}{\rho_{4,\infty}}

\newcommand{\dd}{\,\mathrm d}
\newcommand{\Fmap}{\mathcal F}
 \allowdisplaybreaks[2]
\begin{document}

\title{Exact ground states and moment relaxations of a frustrated projective spin model}

\author[1]{\fnm{Daniel} \sur{Keren}}
\email{dkeren@ds.haifa.ac.il}
\author[2,3]{\fnm{Alan} \sur{Zhang}\,\orcidlink{0009-0000-1187-0755}}
\email{zhana142@mcmaster.ca}
\author[4]{\fnm{Ye} \sur{Zhou}~(\begin{CJK*}{UTF8}{gbsn}周烨\end{CJK*})\,\orcidlink{0009-0004-7050-7736}}
\email{ye.zhou.horizon@gmail.com (zhouye@szbl.ac.cn)}

\affil[1]{\orgdiv{Department of Computer Science}, \orgname{University of Haifa}, \orgaddress{\city{Haifa}, \country{Israel}}}
\affil[2]{\orgdiv{Department of Physics and Astronomy}, \orgname{McMaster University}, \orgaddress{\city{Hamilton}, \state{Ontario}, \postcode{L8S 4M1}, \country{Canada}}}
\affil[3]{\orgname{Perimeter Institute for Theoretical Physics}, \orgaddress{\city{Waterloo}, \state{Ontario}, \postcode{N2L 2Y5}, \country{Canada}}}
\affil[4]{\orgdiv{Institute of Systems and Physical Biology}, \orgname{Shenzhen Bay Laboratory}, \orgaddress{\city{Shenzhen}, \postcode{518055}, \country{China}}}

\abstract{We study classical projective spins on the square lattice whose horizontal and vertical bonds favor rotations by $\pi/2$ about orthogonal spin axes. Around a plaquette these rotations compose to a rotation by $2\pi/3$, and no configuration satisfies every bond. We determine at which degree the moment hierarchy is exact for this model. At degree six it is exact on a single plaquette: a sum of squares on four spins gives the ground-state energy density, an algebraic number of degree five, and every optimal solution of this relaxation is, on observables of the projective spins, a mixture of the eight periodic stripe ground states. At degree four it is not exact: the relaxation attains the ground-state energy on the $4\times4$ and $8\times8$ tori, but in infinite volume its value lies below the ground-state energy by an amount between $2.92\times10^{-6}$ and $3.34\times10^{-6}$, and none of its optimal solutions has correlations periodic with period eight, unlike the stripe ground states. The proofs use exact algebraic and rational identities and interval and ball arithmetic.}


\maketitle

\section{Introduction}\label{sec:intro}

Classical projective spins, known in the nematic literature as directors, are unit vectors $n\in\R^3$ with $n$ and $-n$ identified; they appear in lattice models of nematic order \cite{LebwohlLasher1972,KunzZumbach1992,vanEnterShlosman2005}. Bond-dependent exchange is central to compass and Kitaev-type models \cite{NussinovVanDenBrink2015,JackeliKhaliullin2009}, and exchange twisted by a rotation attached to each bond, in effect an $SO(3)$ gauge field in spin space, arises in anisotropic magnets and in spinor gases with synthetic gauge fields \cite{Shekhtman1992,SunYeLiu2015,LacroixMendelsMila2011}. We study the square-lattice energy
\begin{equation}\label{eq:intro-model}
 E(n)=\sum_{i\in\Z^2}\sum_{\mu=x,y}\bigl[1-(n_i^{\mathsf T}R_\mu n_{i+e_\mu})^2\bigr],
\end{equation}
in which a horizontal bond favors the quarter turn $R_x$ about the first spin axis and a vertical bond favors the quarter turn $R_y$ about the second. For unit vectors each bond term equals $\norm{n_i\times R_\mu n_{i+e_\mu}}^2$, a projective alignment energy of the kind used to couple color channels in image restoration \cite{KerenGotlib1998}. The preferred turns are incompatible around a plaquette, since the holonomy $R_xR_yR_x^{\mathsf T}R_y^{\mathsf T}$ is a rotation by $2\pi/3$ about $(1,-1,1)$. The same optimization over local spin frames arises in attempts to ease the sign problem of quantum spin models by local changes of basis \cite{Hangleiter2020,Klassen2020}. Even though no configuration satisfies every bond, we determine the ground-state energy and all translation-invariant ground states exactly.

Classical lower bounds for frustrated magnets either minimize the energy of small clusters separately \cite{Anderson1951,LyonsKaplan1964,HaydenKaplanMahanti2010} or relax the local length constraints to a global one \cite{LuttingerTisza,LyonsKaplan,SchmidtRichter2022}. The plaquette cluster bound of \eqref{eq:intro-model} is zero. A director along the holonomy axis $(1,-1,1)$ at the lower left corner of a plaquette, carried to the other corners by the preferred turns, satisfies all four bonds, but such plaquettes do not fit together: the plaquette to its right would have the director $R_x^{\mathsf T}(1,-1,1)=(1,1,1)$ at its lower left corner, which is not on the axis. The certificate of Theorem~\ref{thm:ground} corrects the plaquette energy by polynomial terms of degree at most six whose translates cancel, and with this correction the plaquette bound is exact.

The moment and sum-of-squares hierarchies of Lasserre and Parrilo \cite{Lasserre2001,Parrilo2003} have recently been adapted to general translation-invariant classical spin models by Paul and Refael \cite{PaulRefael2026}, who prove that the bounds converge as both the degree and the window grow and compute them for several frustrated models; related positivity methods bound correlations and ground-state energies of classical and quantum lattice models \cite{Cho2022,BarthelHubener2012,BaumgratzPlenio2012,Kull2024,Eisert,Huang2016,Wang2024}. We ask what happens at a fixed degree as the window grows. The question is delicate, because a truncated positive moment functional may fail to come from a probability measure even when it extends to the whole lattice \cite{Schlijper1988,Chazottes2012,Goldstein2017,WangNavascues2018}.
Our main result is a two-sided statement about the hierarchy at fixed degree; Section~\ref{sec:model} defines the relaxations.

\begin{theorem}[Main result]\label{thm:main}
For the quarter-turn energy \eqref{eq:intro-model}:
\begin{enumerate}
\item[(a)] \emph{Degree six is exact on one plaquette.} The relaxation of degree six on the $2\times2$ window, its infinite-volume version and the ground-state energy density all equal $r_0=0.23344084953916\ldots$, an algebraic number of degree five. Every optimal moment functional of degree six agrees, on observables of the projective spins (polynomials even in each spin), with a mixture of the eight periodic stripe ground states.
\item[(b)] \emph{Degree four is not exact.} The relaxation of degree four attains $r_0$ on the $4\times4$ and $8\times8$ tori, but its infinite-volume value $\rinf$ satisfies $2.92\times10^{-6}<r_0-\rinf<3.34\times10^{-6}$.
\end{enumerate}
\end{theorem}

Part (a) combines Theorem~\ref{thm:ground} and Proposition~\ref{prop:face}, and part (b) is Theorem~\ref{thm:qt-strict}. In part (a) the hierarchy is exact at a fixed low degree on a single plaquette, and not only in the limit of growing degree and window; in finite dimension, finite convergence holds under standard optimality conditions \cite{Nie}. We show this for the model \eqref{eq:intro-model} and a neighborhood of it (Remark~\ref{rem:robust}), not for general models as in \cite{PaulRefael2026}. The degree-six bound also gives a classification. A sum of squares of degree six on a single plaquette certifies $r_0$, and its zeros determine the configuration of each plaquette from that of any neighboring plaquette, so that the ground states are eight periodic stripes: two orientations, each with four translates. The relaxation therefore recovers the ground states and not only their energy.

Part (b) shows that small periodic systems can suggest an exactness that the bulk relaxation does not have. The lower bound on the deficit $r_0-\rinf$ comes from a Gaussian-damped infinite-volume functional, and the pullback of a feasible functional on a torus gives an independent, weaker proof that the deficit is positive; the upper bound comes from a rational sum of squares on a $12\times12$ window. The two degrees also differ in their optimal solutions: every optimal functional of degree four carries spectral weight at least $2(r_0-\rinf)$ off the reciprocal grid of period eight, where the stripes carry none (Proposition~\ref{prop:offgrid}).

\begin{remark}[Robustness]\label{rem:robust}
Exactness at degree six does not depend on the symmetry of \eqref{eq:intro-model}. For all couplings and rotation angles near the values $1$ and $\pi/2$ of \eqref{eq:intro-model}, the relaxation of degree six on the $2\times2$ window remains exact, and its value is the smaller of the energy densities of the two stripe orientations 
continued to these parameters (Theorem~\ref{thm:stability}, proved in Appendix~\ref{app:stability}). Away from the reference point one orientation is in general strictly preferred. The certificate is then continued, and an additional sum of squares of degree six, which vanishes on the winning stripe, accounts for the energy difference. The required nondegeneracy is a rank condition on the coefficient map of the certificate; compare the stability theory of semidefinite relaxations in finite dimension \cite{CifuentesAgarwalParriloThomas}. The strict gap at degree four persists as well, since the functional of Appendix~\ref{app:damped} remains feasible and its energy and the ground-state energy density depend continuously on the parameters; a gap that survives perturbation is familiar from \cite{DBLP:journals/sensors/AlfassiKR21}. The rest of the paper does not use this remark.
\end{remark}

Several steps of the proofs are computer assisted. Numerical solvers only find the certificates, and no solver output enters a proof: each certificate is a finite object, with exact algebraic or rational coefficients or a finite list of inequalities decided in interval or ball arithmetic \cite{Rump2010,Johansson2017}. The certificates and verification programs are archived with the paper.

Section~\ref{sec:model} defines the model and the moment relaxations, derives the block form of the degree-four conditions, and states the results. Section~\ref{sec:quarterturn} proves Theorem~\ref{thm:ground} and Proposition~\ref{prop:face}, Section~\ref{sec:qt-strict} proves Theorem~\ref{thm:qt-strict} and Proposition~\ref{prop:offgrid}, and Section~\ref{sec:discussion} lists open questions. Appendix~\ref{app:base-certificate} contains the algebraic certificates, the zero set, and the checks of the torus witnesses and the window dual; Appendix~\ref{app:damped} constructs the Gaussian-damped witness, and Appendix~\ref{app:stability} proves the stability statement of Remark~\ref{rem:robust}.

\section{Model, relaxations and main results}\label{sec:model}

\subsection{The model}\label{sec:model-def}

Let $e_x=e_1$ and $e_y=e_2$ be the coordinate unit vectors of $\Z^2$. A spin $n_i$ is a unit vector in $\R^3$ with $n_i$ and $-n_i$ identified, so the single-spin space is $\RP^2$. Write $R_x(\theta)$ and $R_y(\theta)$ for the right-handed rotations by $\theta$ about the first and second coordinate axes in spin space. For $p=(J_x,J_y,\theta_x,\theta_y)$ with $J_x,J_y>0$, set
\begin{equation}\label{eq:fmodel}
 f_p(n)=\sum_{\mu=x,y}J_\mu\left[1-(n_0^{\mathsf T}R_\mu(\theta_\mu)n_{e_\mu})^2\right].
\end{equation}
The energy on the rectangular torus $\Lambda=(\Z/L_x\Z)\times(\Z/L_y\Z)$ is $E_p(n)=\sum_{i\in\Lambda} f_p(\tau_i n)$, where $(\tau_i n)_j=n_{i+j}$. On a torus with a side of length two, both bonds between the same two sites are counted. The ground-state energy density is
\begin{equation}\label{eq:rho-physical}
 e_*(p)=\inf_{\mu\in\mathcal I}\int f_p\,\dd\mu,
\end{equation}
where $\mathcal I$ is the set of translation-invariant probability measures on $(\RP^2)^{\Z^2}$. The infimum is attained by compactness.

The reference point is $p_0=(1,1,\pi/2,\pi/2)$, and a quantity written without its argument is evaluated at $p_0$. The rotations are
\[
 R_x=\begin{pmatrix}1&0&0\\0&0&-1\\0&1&0\end{pmatrix},\qquad
 R_y=\begin{pmatrix}0&0&1\\0&1&0\\-1&0&0\end{pmatrix},
\]
and the energy is \eqref{eq:intro-model}.
The energy is invariant under lattice translations, under the interchange of $x$ and $y$ combined with the spin rotation $S(a,b,c)=(b,a,-c)$, which satisfies $SR_xS^{\mathsf T}=R_y$, and under the reflections $(x,y)\mapsto(-x,y)$ and $(x,y)\mapsto(x,-y)$ combined with the spin maps $\diag(1,-1,1)$ and $\diag(-1,1,1)$, respectively.

\subsection{Moment relaxations}\label{sec:moments}

Let $\Omega\subset\Z^2$ be a finite window containing a bond of the energy in each lattice direction. A moment functional of degree $2r$ on $\Omega$ is a real linear functional $\mathcal L$ on polynomials of degree at most $2r$ in the coordinates of the unit vectors $n_i$, $i\in\Omega$. It satisfies $\mathcal L(1)=1$, $\mathcal L(g^2)\ge0$ for $\deg g\le r$, and $\mathcal L((|n_i|^2-1)h)=0$ for $\deg h\le 2r-2$. We require $\mathcal L(m)=\mathcal L(m')$ whenever two monomials $m,m'$ in the spins of $\Omega$ differ by a lattice translation, and call a functional with these properties feasible. Since the objective and the constraints are invariant under a sign change of any single spin, we may average over independent sign changes at every site. Let $\rho_{2r,\Omega}^{\mathrm{open}}(p)$ be the minimum of $\mathcal L(f_p)$ under these constraints, the superscript indicating that no periodic identifications are imposed. On a finite torus $\Lambda$ we impose the same constraints with the periodic identifications and denote the minimum by $\rho_{2r,\Lambda}^{\mathrm{tor}}(p)$. On $\Z^2$ the constraints must hold on every finite subset, and we denote by $\rho_{2r,\infty}(p)$ the minimum of $\mathcal L(f_p)$ over these infinite-volume functionals; it is attained by compactness, since all moments are bounded and each constraint involves finitely many of them. Every invariant probability measure gives a feasible functional, so $\rho_{2r,\infty}(p)\le e_*(p)$: each relaxation value is a lower bound on the ground-state energy density. The dual problem certifies such lower bounds by sums of squares. On a finite window, an identity
\begin{equation}\label{eq:sos-dual}
 f_p-\gamma=\sum_j g_j^2+\sum_l h_l\bigl(|n_{i_l}|^2-1\bigr)
\end{equation}
modulo translations, with $\deg g_j\le r$ and $\deg h_l\le 2r-2$, gives $\mathcal L(f_p)\ge\gamma$ for every feasible $\mathcal L$, since $\mathcal L$ is nonnegative on squares and vanishes on the sphere relations and on differences of translated monomials. The certificate of Theorem~\ref{thm:ground} is of this form, and the upper bound in Theorem~\ref{thm:qt-strict} uses one whose residual is bounded explicitly (Appendix~\ref{app:base-certificate}). The underlying theory of polynomial positivity is developed in \cite{Putinar1993,Schmudgen1991,Laurent2009}, and its translation-invariant lattice version in \cite{PaulRefael2026}.

At degree four the feasibility conditions have a block form, which we use throughout: positivity of the covariance of the single-site projectors $n_in_i^{\mathsf T}$ across all sites, and positivity of a pair matrix for every pair of distinct sites. Both are made precise below. For $n\in\R^3$ let
\[
q(n)=\operatorname{vec}_{\mathrm{sym}}(nn^{\mathsf T})\in\R^{6}
\]
in orthonormal Frobenius coordinates: diagonal entries have weight one and off-diagonal entries weight $\sqrt2$. Write $u=\operatorname{vec}_{\mathrm{sym}}I_3$. For unit vectors,
\[
u^{\mathsf T}q(n)=1,\qquad \norm{q(n)}=1.
\]
After averaging over independent site signs, a translation-invariant degree-four functional is described by
\[
m=\mathcal L(q(n_0)),\qquad
T(d)=\mathcal L[q(n_0)q(n_d)^{\mathsf T}],\qquad
C(d)=T(d)-mm^{\mathsf T},
\]
and we write $M=\operatorname{vec}_{\mathrm{sym}}^{-1}m$ for the one-site second moment. The realignment map $\mathcal R$ sends $T(d)$ to the pair matrix
\begin{equation}\label{eq:realignment}
(\mathcal RT(d))_{(a,b),(c,e)}
=\mathcal L[n_0^a n_0^c n_d^b n_d^e],
\qquad 1\le a,b,c,e\le 3.
\end{equation}

\begin{proposition}[Parity characterization]\label{prop:complete}
A translation-invariant degree-four functional is feasible if and only if
\begin{align}
&u^{\mathsf T}m=1,\qquad M\succeq0,\qquad
T(d)u=T(d)^{\mathsf T}u=m,\label{eq:constraints-trace}\\
&T(-d)=T(d)^{\mathsf T},\qquad
[C(j-i)]_{i,j\in X}\succeq0,\label{eq:constraints-cov}\\
&\mathcal RT(d)\succeq0\quad(d\ne0),\label{eq:constraints-pair}
\end{align}
and the four indices of $T(0)$ are fully symmetric. On $\Z^2$, $X$ ranges over all finite sets of sites; on a window or a torus, $X$ ranges over all its subsets and $d$ over all differences of two of its sites.
\end{proposition}

\begin{proof}
Split the moment matrix indexed by the monomials of degree at most two according to the parity at each site. The even block is indexed by $1$ and all $q(n_i)$; its Schur complement at the constant entry is exactly the covariance block in \eqref{eq:constraints-cov}. There is one block $M$ for the monomials odd at a single site and one block $\mathcal RT(j-i)$ for each pair of distinct sites. All entries outside these blocks are odd in some spin, so independent sign averaging makes them vanish. The sphere identities multiplied by monomials of degree at most two give \eqref{eq:constraints-trace}, and since $T(0)$ contains moments of a single spin, its four indices are fully symmetric. Conversely, given $m$ and $T$ satisfying these conditions, define $\mathcal L$ on monomials even in every site by $m$ and $T$, which is consistent because $T(0)$ is fully symmetric and $T(-d)=T(d)^{\mathsf T}$, and set it to zero on all other monomials. Its moment matrix consists of the blocks above, so it is positive semidefinite, and \eqref{eq:constraints-trace} gives every sphere relation.
\end{proof}

On $\Z^2$ the kernel $T(d)$, $d\in\Z^2$, has the matrix Herglotz representation (see \cite{Rudin1962})
\begin{equation}\label{eq:herglotz}
T(d)=\int_{\T^2}e^{ik\cdot d}\dd\mu(k),\qquad
\mu\succeq0,\qquad \mu(\cdot)\,u=m\,\delta_0,
\end{equation}
where $\T^2=\R^2/2\pi\Z^2$ and $\mu$ is a matrix-valued measure. A torus functional pulls back to $\Z^2$: replacing each lattice spin by its image in the torus maps squares to squares, sphere relations to sphere relations and bonds to bonds. Restricting an infinite-volume functional to a window gives a feasible window functional. For a window $\Omega$ and a torus $\Lambda$, the relaxation values therefore satisfy
\begin{equation}\label{eq:variational-directions}
\rho_{4,\Omega}^{\mathrm{open}}
\le\rinf
\le\rho_{4,\Lambda}^{\mathrm{tor}}.
\end{equation}

\subsection{Main results}\label{sec:results}

Let $s$ be the unique root of
\begin{equation}\label{eq:quintic}
 16s^5-16s^4-s+2=0,\qquad 0.888<s<0.889,
\end{equation}
and set
\begin{equation}\label{eq:r0}
 r_0=2+\frac{5s^2-12s^4}{2}=0.23344084953916243412\ldots .
\end{equation}
Eliminating $s$ from \eqref{eq:quintic} and \eqref{eq:r0} gives
\[
 1024r_0^5-5120r_0^4+8896r_0^3-6664r_0^2+2281r_0-268=0.
\]
Both quintics are irreducible modulo $3$ (by trial division over $\mathbb F_3$), hence over $\Q$, and $r_0$ has degree five over $\Q$.

\begin{figure}[!htb]
\centering
\includegraphics[width=129mm]{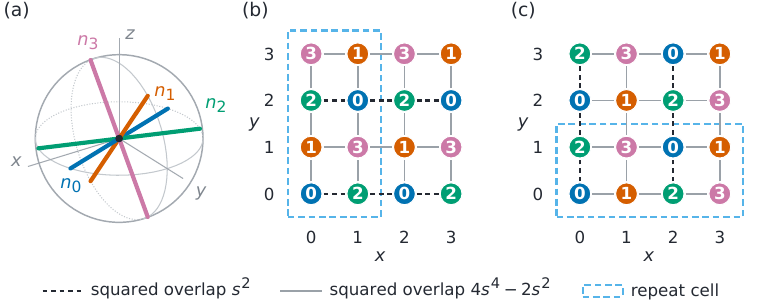}
\caption{The stripe ground states. (a) The four directors $n_0,\dots,n_3$ of Table~\ref{tab:stripes}, drawn as headless segments through the center of the unit sphere. (b) The stripe $A_0$ and (c) the stripe $B_0$: each site carries the director $n_k$, or $Sn_k$ in (c), with the label $k$ given by color and numeral. Dashed bonds have squared overlap $(n_i^{\mathsf T}R_\mu n_j)^2=s^2$ and solid bonds $4s^4-2s^2$; they occur in the ratio $1:3$. Dashed outlines mark the rectangular repeat cells}
\label{fig:stripes}
\end{figure}

The four directors in Table~\ref{tab:stripes} are defined by $P=\sqrt{s}$, $Q=\sqrt{1-s}$ and
\begin{equation}\label{eq:UV}
 U=\frac{-1-s/2-2s^2-2s^3+8s^4}{P},\qquad
 V=\frac{s/2-2s^2+2s^3}{Q}.
\end{equation}
Their origin is explained in Section~\ref{sec:quintic}.
We use the stripe configurations $A_t(x,y)=n_{(2x+y+t)\bmod4}$ and $B_t(x,y)=S n_{(x+2y+t)\bmod4}$, $0\le t<4$, with signs understood projectively; see Fig.~\ref{fig:stripes}. Their period lattices are
\begin{equation}\label{eq:period-lattices}
 \Lambda_A=\{(x,y):2x+y\equiv0\pmod4\},\qquad
 \Lambda_B=\{(x,y):x+2y\equiv0\pmod4\},
\end{equation}
and their rectangular repeat cells are $2\times4$ and $4\times2$.

\begin{table}[!htb]
\centering
\caption{The four directors of the $A$ stripe, with $P,Q,U,V$ as in \eqref{eq:UV}. The $B$ stripe is obtained by applying the spin rotation $S(a,b,c)=(b,a,-c)$ and interchanging the lattice axes}
\label{tab:stripes}
\begin{tabular}{clrrr}
\toprule
$k$ & $n_k$ & $n_k^x$ & $n_k^y$ & $n_k^z$\\
\midrule
0 & $(P,Q,0)$ & $0.94264216$ & $0.33380497$ & $0$\\
1 & $(0,U,V)$ & $0$ & $0.59482225$ & $0.80385726$\\
2 & $(P,-Q,0)$ & $0.94264216$ & $-0.33380497$ & $0$\\
3 & $(0,-U,V)$ & $0$ & $-0.59482225$ & $0.80385726$\\
\bottomrule
\end{tabular}
\end{table}

\begin{theorem}[Exact ground states]\label{thm:ground}
At the reference point,
\[
 e_*(p_0)=\rho_{6,\{0,1\}^2}^\mathrm{open}(p_0)=\rho_{6,\infty}(p_0)=r_0.
\]
The minimizing invariant measures are exactly the convex combinations of the uniform orbit measures on $\{A_t\}$ and on $\{B_t\}$. On a rectangular torus with both sides at least two, the energy density equals $r_0$ if and only if
\[
 (2\mid L_x,\ 4\mid L_y)\quad\text{or}\quad(4\mid L_x,\ 2\mid L_y),
\]
and every minimizing configuration on such a torus is, up to sign choices, a stripe $A_t$ or $B_t$ whose period lattice contains $L_x\Z\times L_y\Z$. There is a nonnegative polynomial $W_0$ of degree six in the four spins of a plaquette whose only zeros, up to signs, are the restrictions of the eight stripes to the plaquette, and for every torus with sides at least two,
\begin{equation}\label{eq:qt-calibration}
 E(n)-r_0|\Lambda|=\sum_{i\in\Lambda}W_0(\tau_i n).
\end{equation}
\end{theorem}

The classification concerns invariant minimizing measures and periodic configurations that attain the bound; the energy density of a single infinite configuration is unchanged by defects of zero density. Section~\ref{sec:quarterturn} contains the proof.

\begin{remark}[Nondegenerate zeros]\label{rem:nondegenerate}
The zeros of $W_0$ are nondegenerate: in orthonormal tangent coordinates its Hessian at each zero is strictly greater than $(7/100)I$ (Appendix~\ref{app:zeros}). The present paper does not use this bound. The companion paper \cite{KZZ2} takes $W_0$ as a local potential and proves phase coexistence at low temperature; it uses this bound and the column echelon form of the certificate matrices (Appendix~\ref{app:calibration}).
\end{remark}

\begin{proposition}[Optimal moments of degree six]\label{prop:face}
Let $\mathcal L$ be a moment functional of degree six on the window $\{0,1\}^2$, or on $\Z^2$, with $\mathcal L(f_{p_0})=r_0$. Then there is $\lambda\in[0,1]$ such that
\[
 \mathcal L(g)=\lambda\,\bar\mu_A(g)+(1-\lambda)\,\bar\mu_B(g)
\]
for every polynomial $g$ of degree at most six that is even in each spin, where $\bar\mu_A$ and $\bar\mu_B$ are the uniform orbit measures on $\{A_t\}$ and on $\{B_t\}$.
\end{proposition}

Section~\ref{sec:face} contains the proof.

Let $\delta_\infty=r_0-\rinf$ be the deficit of the infinite-volume relaxation of degree four.

\begin{theorem}[Gap at degree four]\label{thm:qt-strict}
The deficit satisfies
\begin{equation}\label{eq:qt-certified}
 2.92350106\times10^{-6}<\delta_\infty<3.339752138\times10^{-6}.
\end{equation}
A feasible functional of degree four on the $56\times56$ torus already proves strict inequality, with $\delta_\infty>4.95718182\times10^{-7}$. The relaxations of degree four on the $4\times4$ and $8\times8$ tori attain $r_0$.
\end{theorem}

Section~\ref{sec:qt-strict} contains the proof.

For a feasible infinite-volume functional $\mathcal L$ of degree four, let $\mu_{\mathcal L}$ be the matrix-valued measure of \eqref{eq:herglotz}, call $\tr\mu_{\mathcal L}(B)$ the spectral weight of $\mathcal L$ on a set $B\subset\T^2$, and let $S_8=(\pi/4)\Z^2$ modulo $2\pi$ be the reciprocal grid of period eight.

\begin{proposition}[Forced spectral weight at degree four]\label{prop:offgrid}
Every feasible infinite-volume functional $\mathcal L$ of degree four satisfies
\[
 \tr\mu_{\mathcal L}(\T^2\setminus S_8)\ge2\,(r_0-\mathcal L(f_{p_0})).
\]
In particular, every optimal functional carries spectral weight at least $2\delta_\infty>5.847\times10^{-6}$ off $S_8$, whereas the stripe orbit measures carry none.
\end{proposition}

The proof, in Section~\ref{sec:spectral}, uses only the exactness of the $8\times8$ torus.

\section{Exact ground states}\label{sec:quarterturn}

\subsection{Origin of the quintic}\label{sec:quintic}

The quintic \eqref{eq:quintic} arises from the two-angle family $P=\cos\alpha$, $Q=\sin\alpha$, $U=\cos\beta$, $V=\sin\beta$ of the directors in Table~\ref{tab:stripes}. At the reference point its energy density is
\[
 E(\alpha,\beta)=\tfrac74-\sin^2(\alpha+\beta)
 -\tfrac12\cos^4\alpha+\tfrac14\cos4\beta.
\]
Eliminating $\beta$ from the stationary equations, with $s=\cos^2\alpha$, gives $s(s-1)(5s-2)(16s^5-16s^4-s+2)=0$. At the root in \eqref{eq:quintic}, the stationary angle $\beta$ is given by $\cos\beta=U$ and $\sin\beta=V$, with $U,V$ as in \eqref{eq:UV}. Direct substitution, reducing modulo \eqref{eq:quintic}, gives unit vectors and the two squared bond overlaps $a_0=s^2$ and $b_0=4s^4-2s^2$ of Fig.~\ref{fig:stripes}, with $r_0=2-(a_0+3b_0)/2$. Thus the stripes give the upper bound $e_*(p_0)\le r_0$. The matching lower bound requires a certificate on all plaquette configurations.

\subsection{Proof of Theorem~\ref{thm:ground}}

The identity \eqref{eq:base-identity}, the positivity of its Gram matrices and the exact determination of its zeros are given in Appendix~\ref{app:base-certificate}. They prove \eqref{eq:qt-calibration} with $W_0\ge0$. Applying a feasible degree-six window functional to \eqref{eq:base-identity} gives $\mathcal L(f_{p_0})\ge r_0$, and the stripe orbit measures attain this bound. Since $\rho^{\mathrm{open}}_{6,\{0,1\}^2}(p_0)\le\rho_{6,\infty}(p_0)\le e_*(p_0)\le r_0$, by restriction, by Section~\ref{sec:moments} and by Section~\ref{sec:quintic}, all three values equal $r_0$. A zero of $W_0$ on a plaquette determines the zero on each neighboring plaquette (Appendix~\ref{app:zeros}). Hence a configuration that attains the bound on a torus is a single stripe, and the conditions on the torus sides follow from \eqref{eq:period-lattices}. If an invariant measure is minimizing, the nonnegative random variable $W_0$ has expectation zero, so by translation invariance $W_0$ vanishes on every plaquette almost surely. The support of the measure therefore lies in the eight stripe configurations, and invariance gives equal weights to the four translates in each orbit. \qed

\subsection{Optimal moments}\label{sec:face}

\begin{proof}[Proof of Proposition~\ref{prop:face}]
Consider first the window $\{0,1\}^2$. We use the notation of Appendix~\ref{app:calibration}: $v_b$ is the vector of monomials of degree at most three in the parity block $b$, $N_b$ and $X_b$ are the matrices in \eqref{eq:base-identity}, and a stripe window is the restriction of one of the eight stripes to $\{0,1\}^2$. For polynomials $g,h$ of degree at most three put $\langle g,h\rangle=\mathcal L(gh)$, write $[g]$ for the class of $g$ modulo the null space of this positive semidefinite form, and call $g$ null if $[g]=0$. Applying $\mathcal L$ to \eqref{eq:base-identity}, and using translation invariance and the sphere relations, gives $\sum_b\mathcal L\bigl((N_b^{\mathsf T}v_b)^{\mathsf T}X_b(N_b^{\mathsf T}v_b)\bigr)=\mathcal L(f_{p_0})-r_0=0$. Every term is nonnegative and $X_b\succ0$, so every entry of $N_b^{\mathsf T}v_b$ is null. The columns of $N_b$ span the coefficient vectors $c$ for which $c^{\mathsf T}v_b$ vanishes at the eight stripe windows. Hence a polynomial in one parity block that vanishes on the eight stripe windows is null.

\emph{Labels.} For an edge $e$ of the plaquette, let $\chi_{a,e}$, $a=1,\dots,8$, be the combinations of $1$ and of the entries of the two projectors $\Pi_i=n_in_i^{\mathsf T}$ on $e$, taken in the span of the eight functions selected by the minor of Appendix~\ref{app:edges}, that take the value $\delta_{ab}$ on the stripe window $b$. They exist by Appendix~\ref{app:edges}, and $\sum_a\chi_{a,e}=1$, since the constant function lies in this span. For two edges $e,e'$ the difference $\chi_{a,e}-\chi_{a,e'}$ is even in each spin and vanishes on the stripe windows, so $\ell_a=[\chi_{a,e}]$ does not depend on $e$. In the same way, for every entry $q$ of a projector $\Pi_i$ on the plaquette,
\begin{equation}\label{eq:face-decode}
 [q]=\sum_aq(a)\,\ell_a,\qquad \sum_a\ell_a=[1],
\end{equation}
where $q(a)$ is the value of $q$ on the stripe window $a$.

\emph{Multiplication by a spin component.} If $g$ has degree at most two and is null, then $\sum_c\norm{[n_i^cg]}^2=\mathcal L(|n_i|^2g^2)=\mathcal L(g^2)=0$, so every $n_i^cg$ is null.

\emph{Orthogonality.} Fix a site $i$, and let $\hat n_{i,a}$ be the director of the stripe $a$ at $i$. The polynomial $\chi_{a,e}(\hat n_{i,a}^cn_i^d-\hat n_{i,a}^dn_i^c)$ has degree three, is odd in $n_i$ and even in the other spins, and vanishes on all stripe windows, so it is null. Hence $[n_i^c\chi_{a,e}]=\hat n_{i,a}^c\,\varphi_{i,a}$ with $\varphi_{i,a}=[(\hat n_{i,a}\cdot n_i)\chi_{a,e}]$, which by the previous step does not depend on $e$. Since $\langle[n_i^c\chi_{a,e}],[n_i^d\chi_{b,e}]\rangle=\mathcal L(n_i^cn_i^d\chi_{a,e}\chi_{b,e})$ is symmetric in $c$ and $d$,
\[
 (\hat n_{i,a}^c\hat n_{i,b}^d-\hat n_{i,a}^d\hat n_{i,b}^c)\,\langle \varphi_{i,a},\varphi_{i,b}\rangle=0 .
\]
The eight directors at a site are distinct projective points (Appendix~\ref{app:edges}), so $\langle \varphi_{i,a},\varphi_{i,b}\rangle=0$ for $a\ne b$. Summing over $c=d$ and using the sphere relation gives $\langle\ell_a,\ell_b\rangle=(\hat n_{i,a}\cdot \hat n_{i,b})\langle \varphi_{i,a},\varphi_{i,b}\rangle$. Thus the $\ell_a$ are orthogonal, $w_a=\norm{\ell_a}^2=\norm{\varphi_{i,a}}^2\ge0$, and $\sum_aw_a=\norm{[1]}^2=1$.

\emph{Reconstruction.} A monomial of degree at most six that is even in each spin is a product $q_1q_2q_3$ of three factors, each equal to $1$ or to an entry of a projector. If $q_2=1$, then \eqref{eq:face-decode} and orthogonality give $\mathcal L(q_1q_3)=\sum_aw_aq_1(a)q_3(a)$. If $q_2=n_j^cn_j^d$, the two previous steps and \eqref{eq:face-decode} give
\[
 \mathcal L(q_1q_2q_3)=\bigl\langle[n_j^cq_1],[n_j^dq_3]\bigr\rangle
 =\sum_aw_a\,q_1(a)\,\hat n_{j,a}^c\hat n_{j,a}^d\,q_3(a)=\sum_aw_a\,(q_1q_2q_3)(a).
\]
Hence $\mathcal L=\sum_aw_a\,\delta_a$ on polynomials of degree at most six that are even in each spin, where $\delta_a$ is evaluation at the stripe window $a$.

\emph{Weights.} By translation invariance, the moments on the two vertical edges of the window are equal, and so are those on the two horizontal edges. Applying \eqref{eq:face-decode} on parallel edges, and using that the evaluations at the eight stripe windows on an edge are linearly independent (Appendix~\ref{app:edges}), shows that $w$ is invariant under the label permutations induced by $e_x$ and $e_y$, which act transitively on each orbit (Appendix~\ref{app:zeros}). Hence $w$ is constant on each orbit, which is the claim with $\lambda=\sum_tw_{A_t}$. On $\Z^2$ the identity \eqref{eq:base-identity} holds on every plaquette, so a polynomial in one parity block that is supported on one plaquette and vanishes on the stripe configurations is null. Index the interpolating functions by the eight stripe configurations $\sigma\in\{A_t,B_t\}$. For two edges of one plaquette, the difference of the functions of $\sigma$ is then null; any two edges are joined by a chain of plaquettes, so the class $\ell_\sigma$ is the same for all edges. Before multiplying by $n_j^c$, take the interpolating function on an edge next to $j$. The steps above then apply verbatim to monomials whose factors lie in different plaquettes, and the weights do not depend on the plaquette. Conversely, both orbit measures attain $r_0$.
\end{proof}

\section{The degree-four gap}\label{sec:qt-strict}

This section proves Theorem~\ref{thm:qt-strict} and Proposition~\ref{prop:offgrid}.

\subsection{Proof of Theorem~\ref{thm:qt-strict}}\label{sec:strict-proof}

Table~\ref{tab:bounds} collects the certified energies used in the proof. Feasible functionals with rational moments (witnesses) on the $L\times L$ tori for $L=44$, $48$ and $56$ satisfy every condition of Proposition~\ref{prop:complete}; Appendix~\ref{sec:strict-certificate} describes the verification. The $56\times56$ witness has energy $e=0.23344035382097999601\ldots$ per site, and exact comparison with the root of \eqref{eq:quintic} gives $r_0-e>4.95718182\times10^{-7}$. Pullback to $\Z^2$ proves strict inequality. The sharper lower bound in \eqref{eq:qt-certified} comes from the Gaussian-damped infinite-volume functional of Appendix~\ref{app:damped}, which satisfies every condition of Proposition~\ref{prop:complete} and has energy below $r_0-2.92350106\times10^{-6}$.

For the upper bound, a rational sum of squares on the $12\times12$ window, with the residual bounded monomial by monomial as in Appendix~\ref{sec:strict-certificate}, certifies
\begin{equation}\label{eq:windowfloor}
 \rho_{4,\{0,\ldots,11\}^2}^\mathrm{open}\ge
 \frac{155145836637614135930016838245723071}
 {664613997892457936451903530140172288}.
\end{equation}
Restriction \eqref{eq:variational-directions} and root isolation give the upper bound on $\delta_\infty$. The two small tori have separate exact dual certificates of degree four at $r_0$, which the stripes attain. \qed

\begin{table}[t]
\centering
\caption{Certified energies per site of the degree-four relaxations. Feasible functionals on tori and on $\Z^2$ bound $\rinf$ from above and hence $\delta_\infty$ from below; the window sum of squares bounds $\rinf$ from below. Energies of the feasible functionals are rounded; the exact values are rational, or enclosed in a ball of radius below $10^{-24}$ for the Gaussian-damped functional}
\label{tab:bounds}
\begin{tabular}{@{}llll@{}}
\toprule
Domain & Certificate & Energy per site & Bound on $\delta_\infty$\\
\midrule
\multicolumn{4}{@{}l}{\emph{Degree six}}\\
$2\times2$ window & algebraic sum of squares & $r_0$ & --\\
\addlinespace[3pt]
\multicolumn{4}{@{}l}{\emph{Degree four}}\\
$4\times4$ torus & algebraic dual & $r_0$ & --\\
$8\times8$ torus & algebraic dual & $r_0$ & --\\
$44\times44$ torus & rational moments & $0.233440832031682$ & $>1.7507480\times10^{-8}$\\
$48\times48$ torus & rational moments & $0.233440749026636$ & $>1.00512526\times10^{-7}$\\
$56\times56$ torus & rational moments & $0.233440353820980$ & $>4.95718182\times10^{-7}$\\
$\Z^2$ & Gaussian-damped moments & $0.233437926038096$ & $>2.92350106\times10^{-6}$\\
$12\times12$ window & rational sum of squares & $\ge0.233437509787024$ & $<3.339752138\times10^{-6}$\\
\bottomrule
\end{tabular}
\end{table}

\begin{figure}[t]
\centering
\includegraphics[width=129mm]{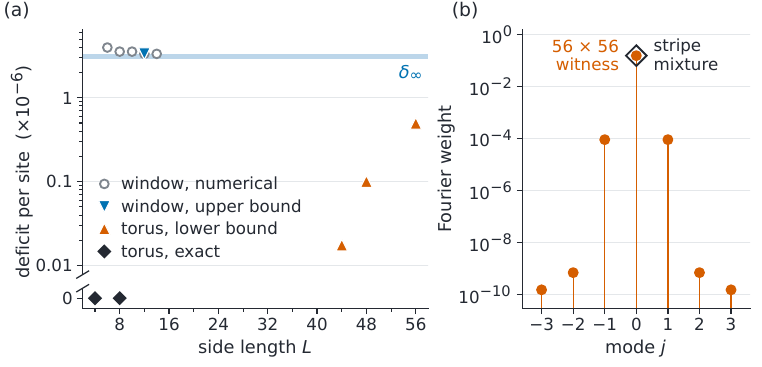}
\caption{The degree-four deficit and its spectral signature. (a) Deficit per site, $r_0$ minus the relaxed energy, against the side $L$ of the window or torus. Window values bound the deficit $\delta_\infty$ from above (circles: numerical optima; downward triangle: certified bound, which nearly coincides with the numerical value at $L=12$), and torus witnesses bound it from below (upward triangles); the $4\times4$ and $8\times8$ tori have deficit zero (bottom strip). The band is the certified bracket \eqref{eq:qt-certified}. (b) Fourier weights of the projector correlations at $k_x=\pi$, with $k_y=2\pi j/56$, for the $56\times56$ witness and for the equal mixture of the eight stripes; the mixture has no weight at $j\ne0$. Off-grid weights are not energies: Proposition~\ref{prop:offgrid} bounds the deficit by half the total off-grid weight}
\label{fig:quartic}
\end{figure}

Table~\ref{tab:bounds} and Fig.~\ref{fig:quartic}(a) show the different roles of tori and windows: by \eqref{eq:variational-directions}, tori bound $\rinf$ from above and windows from below. The exactness of the $4\times4$ and $8\times8$ tori is therefore consistent with a strictly positive bulk deficit, and the deficit becomes visible only on larger tori: the certified torus bound on $\delta_\infty$ increases from $1.75\times10^{-8}$ at $L=44$ to $4.96\times10^{-7}$ at $L=56$ (Table~\ref{tab:bounds}).

\subsection{Spectral structure}\label{sec:spectral}

\begin{proof}[Proof of Proposition~\ref{prop:offgrid}]
Let $\Omega=\{0,\dots,7\}^2$, let $G=\Z^2/8\Z^2$, and for $z\in\Omega$ let $\iota_z:G\to z+\Omega$ be the bijection onto the translated window. Transport $\mathcal L$ along $\iota_z$ to a functional $\mathcal L^z$ on the torus $G$, and let $\bar{\mathcal L}$ be the average of the $\mathcal L^z$ over $z\in\Omega$. Distinct sites of $G$ go to distinct sites of $\Z^2$, so each $\mathcal L^z$ is a positive functional of degree four on the spins of $G$ that satisfies the sphere relations, and the average is moreover translation invariant. Hence $\bar{\mathcal L}$ is feasible for the relaxation of degree four on the $8\times8$ torus, and $\bar{\mathcal L}(f_{p_0})\ge r_0$ by Theorem~\ref{thm:qt-strict}. A bond of $G$ in the direction $e_\alpha$ goes to a bond with displacement $e_\alpha$, except for one in eight values of $z$, for which the displacement is $-7e_\alpha$. The bond cost is $1$ minus the Frobenius pairing of $T(d)$ with the orthogonal map $q\mapsto R_\alpha qR_\alpha^{\mathsf T}$, so it changes by at most the nuclear norm of the change of $T$. By \eqref{eq:herglotz},
\[
 \norm{T(-7e_\alpha)-T(e_\alpha)}_*\le\int|e^{-8ik_\alpha}-1|\,\dd\tr\mu_{\mathcal L}(k)\le2\tr\mu_{\mathcal L}(\T^2\setminus S_8),
\]
because the integrand vanishes on $S_8$. Summing the two directions with weight $1/8$ gives $r_0\le\bar{\mathcal L}(f_{p_0})\le\mathcal L(f_{p_0})+\tfrac12\tr\mu_{\mathcal L}(\T^2\setminus S_8)$.
\end{proof}

\section{Discussion}\label{sec:discussion}

In the quarter-turn model, degree six is exact and degree four is not. At degree six a single plaquette certifies the ground-state energy and all optimal solutions come from the stripe states. At degree four the relaxation is exact on the $4\times4$ and $8\times8$ tori but fails by a small amount in infinite volume, and every optimal solution places spectral weight off the reciprocal grid of period eight. Results on the rate of convergence of sum-of-squares bounds, such as \cite{BachRudi}, concern growing degree, whereas here the degree is fixed and only the spatial range grows. Open questions include how far beyond a neighborhood of the reference point exactness at degree six persists (Remark~\ref{rem:robust}), and how much better witnesses or larger windows sharpen the bracket on $\delta_\infty$.

\appendix

\section{Algebraic and interval certificates}\label{app:base-certificate}

This appendix contains the finite algebraic content behind Theorems~\ref{thm:ground} and~\ref{thm:qt-strict}; the replication package gives the files and verification programs.

\subsection{The degree-six certificate}\label{app:calibration}

Let $\Omega=\{0,1\}^2$, and index window monomials by multisets of pairs (site, spin component). Two monomials are in the same class if they differ by a lattice translation. For a polynomial $P$ let $\kappa(P)$ denote its vector of coefficient sums over these classes. If $\kappa(P)=0$, the sum of its translates on every torus vanishes, with sites taken modulo the periods. On an open box the same sum is a boundary term, since a monomial and its translate contribute equally away from the boundary. On a torus with a side of length two, both bonds between the same two sites are counted, as in Section~\ref{sec:model-def}.

The monomials of degree at most three split according to their parity at each of the four sites, as in the symmetry reduction of sum-of-squares problems \cite{GatermannParrilo2004}. There are fifteen blocks: the even block (size $25$), four blocks odd at one site (size $67$), six odd at two sites (size $9$) and four odd at three sites (size $27$). Products within the blocks generate 1778 even translation classes, and the sphere polynomials multiplied by even monomials of degree at most four give 910 distinct class columns. Write $v_b$ for the monomial vector of block $b$.

In the field $\mathbb K=\Q(s)$ with $16s^5-16s^4-s+2=0$, the certificate consists of matrices $N_b$, $X_b$, monomials $m_l$ of degree at most four, sites $w_l\in\Omega$ and coefficients $\lambda_l\in\mathbb K$ satisfying
\begin{equation}\label{eq:base-identity}
\kappa\Bigl(f_{p_0}-r_0-\sum_b v_b^{\mathsf T}N_bX_bN_b^{\mathsf T}v_b
-\sum_l\lambda_l m_l(\lVert n_{w_l}\rVert^2-1)\Bigr)=0.
\end{equation}
Here the columns of $N_b$ span the coefficient vectors $c$ for which $c^{\mathsf T}v_b$ vanishes at the eight stripe windows of $\Omega$. Each $X_b$ is positive definite in the real embedding $0.888<s<0.889$. Thus
\[
W_0=\sum_b (N_b^{\mathsf T}v_b)^{\mathsf T}X_b(N_b^{\mathsf T}v_b)
\]
is nonnegative, and its torus sum equals $E-r_0|\Lambda|$. The two stripe orientations have energy density $r_0$, so this proves $e_*(p_0)=  \rho^{\mathrm{open}}_{6,\{0,1\}^2}(p_0)=r_0$. Every coefficient of \eqref{eq:base-identity} is reduced modulo the quintic and checked to vanish exactly, after the translation classes and class columns have been reconstructed. Positivity is checked separately, in outward-rounded arithmetic at the isolated real root. The matrices $X_b$ have sizes $17$ for the even block, $59$ for the blocks odd at one site, $1$ for the blocks odd at the two ends of an edge, $2$ for those odd at the two ends of a diagonal, and $19$ for the blocks odd at three sites. Each $N_b$ is stored in column echelon form: on a set of pivot rows, one for each column, it is the identity matrix.

The certificate was found by solving the coefficient equations on the face identified by a low-rank numerical moment solution, following \cite{PeyrlParrilo,Laplagne}; algebraic coefficients are needed because a nonnegative polynomial need not admit a rational sum-of-squares representation of the same form \cite{Scheiderer2016}.

\subsection{The zero set}\label{app:zeros}

Since $X_b\succ0$, $W_0$ vanishes at a plaquette configuration only if $N_b^{\mathsf T}v_b=0$ in every block. Each of two subsets of these equations already determines the zero set. The first uses the even block and the six blocks odd at two sites together with the four sphere equations; the second uses the four blocks odd at three sites and the sphere equations. Exact Gr\"obner elimination over $\mathbb K$ gives zero-dimensional quotients of dimension 128 for both. The quotient dimensions are computed by counting standard monomials \cite{CoxLittleOShea2015}.

The eight stripe windows give $8\times2^4=128$ distinct signed solutions, and exact substitution verifies every equation. Since the quotient dimension bounds the number of distinct complex solutions, these are all the solutions at the real embedding, and all are simple. In orthonormal tangent coordinates the Hessian of $W_0$ at each of the eight stripe windows is
\[
 2\sum_b D(N_b^{\mathsf T}v_b)^{\mathsf T}X_b\,D(N_b^{\mathsf T}v_b),
\]
and an interval computation shows that it is strictly greater than $(7/100)I$.

Comparing the projectors on the edge shared by two neighboring plaquettes gives a unique right, left, upper and lower successor for every stripe window. In orbit $A$, horizontal translation acts as two disjoint two-cycles and vertical translation as a four-cycle; the roles are reversed in orbit $B$. This proves the conditions on the torus sides in Theorem~\ref{thm:ground} and the classification of minimizing invariant measures.

\subsection{Edge interpolation}\label{app:edges}

For an edge $e=\{i,j\}$, evaluate the thirteen functions $1$, $(\Pi_i)_{cd}$ and $(\Pi_j)_{cd}$, $c\le d$, on the eight stripe windows. For a horizontal and for a vertical edge, this $8\times13$ matrix has an $8\times8$ minor that contains the constant column and has determinant of absolute value $0.1337808080\ldots$, enclosed in ball arithmetic away from zero. The interpolating functions $\chi_{a,e}$ of Section~\ref{sec:face} therefore exist. Translating an edge permutes the labels. At each site the eight stripes carry the directors $n_k$ and $Sn_k$, $0\le k<4$. Their pairwise absolute overlaps are at most $|n_0\cdot n_2|=2s-1<1$, so they are distinct projective points.

\subsection{The torus witnesses and the window dual}\label{sec:strict-certificate}

Each of the three torus witnesses consists of a common positive integer denominator, the 15 fully symmetric onsite moments, and the two-site correlation matrices for representatives of the displacements; the remaining entries follow from inversion and the two reflection symmetries of Section~\ref{sec:model-def}. The witness data in the replication package use the unnormalized basis $(n_1^2,n_1n_2,n_1n_3,n_2^2,n_2n_3,n_3^2)$, and multiplication by the matrix $F$ of Appendix~\ref{app:unnorm} converts it into the basis of Proposition~\ref{prop:complete}. The identities \eqref{eq:constraints-trace} and $T(-d)=T(d)^{\mathsf T}$, the energy and the positivity of the pair matrices \eqref{eq:constraints-pair} are checked in rational arithmetic. On a torus, the covariance condition in \eqref{eq:constraints-cov} holds if and only if every Fourier block $\hat C(k)=\sum_d C(d)e^{-\mathrm{i}k\cdot d}$ is positive semidefinite. Since $C(d)u=0$, it suffices to check these Hermitian blocks on $u^\perp$, for every $k$ including $k=0$; this is done by interval Cholesky factorizations with outward rounding. This verifies all conditions of Proposition~\ref{prop:complete}, for all pairs of sites and not only for those occurring in the energy. Inserting the rational moments into the two bond terms gives the energies in Table~\ref{tab:bounds}.

For the open-window bound, let $D^{-1}F_b$, with integer matrices $F_b$ and a positive integer $D$, be the Gram factors, and $v_b$ the corresponding vectors of polynomials of degree at most two. Then $G=D^{-2}\sum_b v_b^{\mathsf T}F_bF_b^{\mathsf T}v_b$ is a sum of squares. Average $G$ over the two reflection symmetries of Section~\ref{sec:model-def}; the average is again a sum of squares. In the translation quotient, reduce the square of the third component of each $n_i$ by the sphere relation until no such factor remains. The rational identity after this reduction has the form
\[
  \kappa\Bigl(f_{p_0}-G-r_{\varnothing}-\sum_{\alpha\ne\varnothing}r_\alpha m_\alpha\Bigr)=0,
\]
where $r_{\varnothing}$ is the constant term and $m_\alpha$ runs over the reduced nonconstant monomials. The Gram factors and coefficients are rational, so this expansion is exact. We use $|\mathcal L(m_\alpha)|\le b_\alpha$, where $b_\alpha=1$ unless one of the following sharper bounds applies: an onsite off-diagonal quadratic has bound $1/2$; a product of two single-site quadratics at distinct sites has bound $2^{-k}$ when $k$ of the two are off-diagonal; and an onsite quartic $n_a^2n_b^2$ with $a\ne b$ has bound $1/4$. All these bounds follow from the sphere relations and positivity. For example, $1/2\pm n_an_b=((n_a\pm n_b)^2+n_c^2)/2$ on the sphere. Products of such degree-two inequalities at distinct sites are sums of squares of degree four, which gives the pair bounds by taking the sum or difference of the two products. For the onsite bound, $(n_a^2+n_b^2)^2-4n_a^2n_b^2=(n_a^2-n_b^2)^2$ and $1-(n_a^2+n_b^2)^2=n_c^2(1+n_a^2+n_b^2)$ modulo the sphere. All other monomials of degree four have absolute moment at most one by the Cauchy--Schwarz inequality and the sphere relations. Consequently
\[
 \mathcal L(f_{p_0})\ge r_{\varnothing}-\sum_{\alpha\ne\varnothing}b_\alpha|r_\alpha|.
\]
For the $12\times12$ window the right-hand side is the rational number in \eqref{eq:windowfloor}. The same argument with periodic translation classes verifies the dual certificates of degree four with zero residual for the $4\times4$ and $8\times8$ tori. It is carried out in $\Q(s)$ for the first and in $\Q(s,\sqrt2)$ for the second, since the Fourier blocks of the $8\times8$ torus involve $\cos(\pi/4)$.

\section{The Gaussian-damped witness}\label{app:damped}

This appendix proves the lower bound $\delta_\infty>2.92350106\times10^{-6}$ of Theorem~\ref{thm:qt-strict} by a computer-assisted construction of one feasible infinite-volume functional.

\subsection{Setting}

We write $f=f_{p_0}$, with the spins represented by unit vectors. For a functional $\mathcal L$ define the reward, its total squared bond overlap, by
\[
\mathrm{rew}(\mathcal L)=\sum_{\mu}\mathcal L\bigl((n_0^{\mathsf T}R_\mu n_{e_\mu})^2\bigr)
=\sum_{\mu}\sum_{a,b,c,e}(R_\mu)_{ab}(R_\mu)_{ce}\,\mathcal L\bigl(n^a_0n^c_0\,n^b_{e_\mu}n^e_{e_\mu}\bigr),
\]
so that $\mathcal L(f)=2-\mathrm{rew}(\mathcal L)$. Every feasible infinite-volume functional $\mathcal L$ of degree four gives
\begin{equation}\label{eq:gap-from-reward}
\delta_\infty\ge r_0-\mathcal L(f)=\mathrm{rew}(\mathcal L)-(2-r_0),
\end{equation}
so it suffices to exhibit one feasible $\mathcal L$ and to bound $\mathrm{rew}(\mathcal L)-(2-r_0)$ from below rigorously.

\subsection{Feasibility in unnormalized coordinates}\label{app:unnorm}

In this appendix we use the unnormalized coordinates $q(n)=(n_1^2,n_1n_2,n_1n_3,n_2^2,n_2n_3,n_3^2)$, indexed by the unordered pairs $\{11,12,13,22,23,33\}$, and $u=(1,0,0,1,0,1)^{\mathsf T}$, and define $m$, $M$, $T(d)$ and $C(d)$ as in Section~\ref{sec:moments}. For a $6\times6$ matrix $X$ indexed by pairs, the realignment $\mathcal RX$ is the $9\times9$ matrix $(\mathcal RX)_{(a,b),(c,e)}=X_{\{a,c\},\{b,e\}}$, so that $\mathcal RT(d)$ is the pair matrix \eqref{eq:realignment}. With $F=\diag(1,\sqrt2,\sqrt2,1,\sqrt2,1)$, the Frobenius coordinates of Section~\ref{sec:moments} are $Fm$ and $FT(d)F$, and $Fu=u$. This diagonal change of basis preserves each condition of Proposition~\ref{prop:complete}, so a functional is feasible if and only if it satisfies these conditions in the unnormalized coordinates.

\subsection{The certified functional}

The functional is defined by exactly representable data, obtained by rounding a numerical semidefinite solution; the proof uses only the stored values. The data are:
\begin{itemize}
\item a binary rational $a\simeq0.33844645$, with $m=(a,0,0,a,0,1-2a)^{\mathsf T}$ and $M=\diag(a,a,1-2a)$;
\item $\xi=1000$, $g(d)=\exp(-|d|^2/(2\xi^2))$ and $\eta=2^{-23}$;
\item $165$ frequency classes. Class $i$ has a frequency $k_i\in\R^2$ (a pair of binary rationals), a multiplicity $\nu_i\in\{1,2\}$, and $A_i=\mathsf BL_iL_i^{*}\mathsf B^{\mathsf T}$, where $L_i\in\C^5$ has binary-rational entries and
\[
\mathsf B=\begin{pmatrix}0&0&0&1&1\\1&0&0&0&0\\0&1&0&0&0\\0&0&0&-1&1\\0&0&1&0&0\\0&0&0&0&-2\end{pmatrix}
\]
has columns spanning $u^{\perp}$. The multiplicities sum to $327$;
\item a rational, fully symmetric onsite tensor $Q_4$.
\end{itemize}
Set
\begin{equation}\label{eq:damped-T}
\begin{gathered}
K(d)=\sum_{i}\nu_i\,\mathrm{Re}\bigl(A_ie^{\mathrm{i}k_i\cdot d}\bigr),\\
T(0)=Q_4,\qquad T(d)=mm^{\mathsf T}+(1-\eta)\,g(d)K(d)\quad(d\neq0),
\end{gathered}
\end{equation}
and
\[
W'=Q_4-mm^{\mathsf T}-(1-\eta)K(0).
\]
$K(d)$ is real, and $K(-d)=K(d)^{\mathsf T}$ because each $A_i$ is Hermitian. Since $\mathsf B^{\mathsf T}u=0$, we have $A_iu=0$ and hence $K(d)u=K(d)^{\mathsf T}u=0$, so $T(d)u=T(d)^{\mathsf T}u=m$ for $d\ne0$ follows from $u^{\mathsf T}m=1$.

\begin{lemma}\label{lem:damped-kernel}
If $W'\succeq0$, the covariance condition in \eqref{eq:constraints-cov} holds.
\end{lemma}

\begin{proof}
$C(j-i)=(1-\eta)g(j-i)K(j-i)+\delta_{ij}W'$. The scalar kernel $g(j-i)$ is positive semidefinite, as the Fourier transform of a Gaussian measure. For each frequency class $l$, the kernel $A_le^{\mathrm{i}k_l\cdot(j-i)}$ is positive semidefinite, because $\sum_{i,j} v_i^*A_lv_je^{\mathrm{i}k_l\cdot(j-i)}=w^*A_lw$ with $w=\sum_je^{\mathrm{i}k_l\cdot j}v_j$; so is its complex conjugate, and the real part is their average. The Schur product theorem finishes the proof.
\end{proof}

\begin{lemma}\label{lem:damped-tail}
For $d\ne0$, $\mathcal RT(d)=M\otimes M+(1-\eta)g(d)\,\mathcal RK(d)$, and $\lambda_{\min}(M\otimes M)=\min(a,1-2a)^2$. Suppose that $\|\mathcal RA_i\|_{\mathrm{op}}\le c_i$ for all $i$ and
\[
e^{-(D_0+1)^2/(2\xi^2)}\sum_i\nu_ic_i<\min(a,1-2a)^2.
\]
Then $\mathcal RT(d)\succ0$ for every $d$ with $|d|_\infty>D_0$.
\end{lemma}

\begin{proof}
$\mathcal R$ is linear, commutes with complex conjugation and maps $mm^{\mathsf T}$ to $M\otimes M$. Moreover $\|\mathrm{Re}\,Y\|_{\mathrm{op}}\le\|Y\|_{\mathrm{op}}$, and $g(d)\le e^{-(D_0+1)^2/(2\xi^2)}$ when $|d|_\infty\ge D_0+1$. Weyl's inequality completes the proof.
\end{proof}

\begin{theorem}\label{thm:damped}
The functional $\mathcal L$ defined by \eqref{eq:damped-T} is feasible, and $\mathrm{rew}(\mathcal L)-(2-r_0)\ge2.923501066\times10^{-6}$. Consequently $\delta_\infty>2.92350106\times10^{-6}$.
\end{theorem}

\begin{proof}
By Proposition~\ref{prop:complete}, Lemmas~\ref{lem:damped-kernel} and~\ref{lem:damped-tail}, and \eqref{eq:gap-from-reward}, the theorem reduces to the following six checks, each decided in exact rational arithmetic or in ball arithmetic.
\begin{enumerate}
\item[(C1)] $u^{\mathsf T}m=1$, $Q_4u=m$, $W'u=0$, and $Q_4$ is fully symmetric (exact). With $A_iu=0$, this gives \eqref{eq:constraints-trace}; moreover $M\succ0$, since $0<a<\tfrac12$.
\item[(C2)] $\mathsf B^{\mathsf T}W'\mathsf B\succ0$ (exact rational $LDL^{\mathsf T}$): all five pivots are positive, the smallest above $2.66\times10^{-9}$. Together with $W'u=0$ this gives $W'\succeq0$, hence \eqref{eq:constraints-cov} by Lemma~\ref{lem:damped-kernel}, since $T(-d)=T(d)^{\mathsf T}$ holds by construction.
\item[(C3)] $\mathcal RT(d)\succ0$ for the $8{,}004{,}000$ displacements of the half plane $\{d_1>0\}\cup\{d_1=0,d_2>0\}$ with $0<|d|_\infty\le D_0=2000$ (ball $LDL^{\mathsf T}$ at 96 bits): every pivot is certified positive, and the smallest certified lower bound of a pivot is $5.9166\times10^{-8}$. The other half plane follows because the pair blocks for $d$ and $-d$ are congruent under $(a,b)\mapsto(b,a)$, since $T(-d)=T(d)^{\mathsf T}$.
\item[(C4)] The hypotheses of Lemma~\ref{lem:damped-tail} with $D_0=2000$. Each bound $\|\mathcal RA_i\|_{\mathrm{op}}\le c_i$ is certified by a ball $LDL^{\mathsf T}$ factorization of the real $18\times18$ embedding of $c_i^2I-(\mathcal RA_i)^*\mathcal RA_i$, and the inequality of Lemma~\ref{lem:damped-tail} reads $0.050377<0.104398$, with the left side rounded up and the right side rounded down.
\item[(C5)] $16s^5-16s^4-s+2$ is negative at $0.888$ and positive at $0.889$, and its derivative is positive on $[0.888,0.889]$. Certified bisection then gives $r_0\in[0.2334408495391624341225296\pm2.7\times10^{-26}]$.
\item[(C6)] $\mathrm{rew}(\mathcal L)\in[1.766562073961903711284890\pm4.3\times10^{-25}]$ (ball arithmetic at 256 bits), hence $\mathrm{rew}(\mathcal L)-(2-r_0)\ge2.923501066\times10^{-6}$.\qedhere
\end{enumerate}
\end{proof}

\subsection{Computation}

All checks use exact rational arithmetic or Arb ball arithmetic \cite{Johansson2017}, in which a pivot counts as positive only if its whole ball is positive; all inputs are binary rationals or rationals. An independently written program, included in the replication package, confirms all six checks, deciding (C3) in fixed-point integer arithmetic with rigorous error bounds.

\section{Stability of exactness at degree six}\label{app:stability}

This appendix proves the statement of Remark~\ref{rem:robust} on degree six. We use the notation of Appendix~\ref{app:calibration}, and $p=(J_x,J_y,\theta_x,\theta_y)$ denotes a parameter close to $p_0$.

\subsection{Continued stripes}\label{app:stab-branches}

For angles $\alpha,\beta$ put $P=\cos\alpha$, $Q=\sin\alpha$, $U=\cos\beta$, $V=\sin\beta$, and let the $A$ stripe at $(\alpha,\beta)$ carry the directors
\[
 (P,Q,0),\quad(0,U,V),\quad(P,-Q,0),\quad(0,-U,V)
\]
with label $(2x+y)\bmod4$, as in Table~\ref{tab:stripes}. Its energy density is
\[
\begin{aligned}
 E_A(\alpha,\beta;p)={}&J_x\Bigl[1-\tfrac12\bigl((P^2-Q^2\cos\theta_x)^2+(V^2-U^2)^2\cos^2\theta_x+4U^2V^2\sin^2\theta_x\bigr)\Bigr]\\
 &+J_y\bigl[1-(QU+PV\sin\theta_y)^2\bigr].
\end{aligned}
\]
At $p_0$ this is the function $E(\alpha,\beta)$ of Section~\ref{sec:quintic}. At its stationary point $(\alpha_0,\beta_0)$, 
with $\cos\alpha_0=\sqrt s$, $\sin\alpha_0=\sqrt{1-s}$ and $(\cos\beta_0,\sin\beta_0)=(U,V)$ as in \eqref{eq:UV}, interval evaluation gives $\partial_\alpha^2E=2.64314\ldots$ and Hessian determinant $10.3983\ldots$, so the Hessian is positive definite. By the implicit function theorem there are analytic functions $\alpha(p),\beta(p)$ with value $(\alpha_0,\beta_0)$ at $p_0$ at which $\partial_\alpha E_A=\partial_\beta E_A=0$. Differentiating the energy of a period of the stripe with respect to each spin shows that the derivatives normal to the coordinate plane containing the spin vanish identically, and that the derivatives within that plane at the four labels are $2\partial_\alpha E_A$, $2\partial_\beta E_A$, $-2\partial_\alpha E_A$, $-2\partial_\beta E_A$ in suitably oriented tangent frames. Hence the $A$ stripe at $(\alpha(p),\beta(p))$ is stationary for $E_p$. Let $e_A(p)$ be its energy density.

Since $SR_x(\theta)S^{\mathsf T}=R_y(\theta)$, applying $S$ and interchanging the lattice axes gives a stationary $B$ stripe with directors $(Q',P',0)$, $(U',0,-V')$, $(-Q',P',0)$, $(-U',0,-V')$ and label $(x+2y)\bmod4$, where $P',Q',U',V'$ are the values of $P,Q,U,V$ at the parameter $(J_y,J_x,\theta_y,\theta_x)$. Its energy density is $e_B(p)=e_A(J_y,J_x,\theta_y,\theta_x)$. We call the four translates of each of these two stripes the continued stripes, and their restrictions to $\{0,1\}^2$ the continued windows. 

\begin{theorem}\label{thm:stability}
There is a neighborhood of $p_0$ on which
\[
 \rho^{\mathrm{open}}_{6,\{0,1\}^2}(p)=\rho_{6,\infty}(p)=e_*(p)=\min\{e_A(p),e_B(p)\}.
\]
\end{theorem}

The continued stripes are periodic configurations, so $\rho^{\mathrm{open}}_{6,\{0,1\}^2}(p)\le\rho_{6,\infty}(p)\le e_*(p)\le\min\{e_A(p),e_B(p)\}$, as in the proof of Theorem~\ref{thm:ground}. It remains to prove the lower bound $\min\{e_A,e_B\}$ by an identity of the form \eqref{eq:base-identity}.

\subsection{Frames}\label{app:stab-frames}

For each parity block $b$, evaluate $v_b$ at the eight continued windows. At $p_0$ the rank of this evaluation is $8$, except for the two blocks odd at the two ends of a diagonal, where it is $7$; these ranks are the block sizes of Appendix~\ref{app:calibration} minus the sizes of the matrices $X_b$. A nonzero minor stays nonzero, so the ranks cannot decrease near $p_0$, and eight windows give rank at most $8$. For the two diagonal blocks, an upper bound $7$ follows from two independent annihilators. Put
\[
 k_1=\frac{QV}{PU},\qquad k_2=\frac{P'U'}{Q'V'},\qquad k_3=\frac{P'V'}{Q'U'},\qquad k_4=\frac{V^2P'U'}{U^2Q'V'},
\]
with $P,Q,U,V$ at $(\alpha(p),\beta(p))$. For the diagonal from $i=(0,0)$ to $j=(1,1)$, in the coordinates $n_i^an_j^c$ ordered $xx,xy,xz,yx,yy,yz,zx,zy,zz$, the polynomials $c^{\mathsf T}v_b$ with the coefficient vectors
\[
 c=(k_3,-k_1,k_1k_2,-k_1,k_4,-1,-k_1k_2,1,0)^{\mathsf T}\qquad\text{and}\qquad c=e_{zz}
\]
vanish at all eight continued windows; for the diagonal from $i=(0,1)$ to $j=(1,0)$ the first vector $c$ becomes $(k_3,k_1,-k_1k_2,k_1,k_4,-1,k_1k_2,1,0)^{\mathsf T}$. These are identities in $P,Q,U,V,P',Q',U',V'$. Hence all ranks are constant near $p_0$. Let $Y_b(p)$ be the evaluation columns selected by a nonzero base minor, and
\[
 N_b(p)=\bigl[I-Y_b(p)(Y_b(p)^{\mathsf T}Y_b(p))^{-1}Y_b(p)^{\mathsf T}\bigr]N_b.
\]
The columns of $N_b(p)$ depend analytically on $p$, equal $N_b$ at $p_0$, and span the coefficient vectors $c$ for which $c^{\mathsf T}v_b$ vanishes at the continued windows.

\subsection{The coefficient map}\label{app:stab-map}

Replacing $N_b$ by $N_b(p)$ in \eqref{eq:base-identity}, the coefficient identity becomes a linear system
\[
 \Fmap(p)\xi=y,\qquad \Fmap(p):\R^{8913}\to\R^{1778},
\]
whose unknowns $\xi$ are the upper triangles of the matrices $X_b$ (with the sizes of Appendix~\ref{app:calibration}) and the coefficients of the 910 sphere columns, and whose rows are the 1778 even translation classes; these include every class of the polynomials $f_p$. The column of an entry of $X_b$ is $\kappa$ of the corresponding product of two entries of $N_b(p)^{\mathsf T}v_b$.

The continued $A$ and $B$ stripes are configurations of the $2\times4$ and $4\times2$ tori. For each of them, consider the functional that averages a translation class over the torus, and the sixteen functionals obtained by differentiating this average when a single site of the torus moves in one of two tangent directions. Each of these $34$ functionals annihilates every column of $\Fmap(p)$. Indeed, every entry of $N_b(p)^{\mathsf T}v_b$ vanishes at every continued window, so a product of two entries vanishes there to second order; and a sphere column $m(|n_i|^2-1)$ vanishes with its tangent derivatives.

At $p_0$ an $18\times18$ minor of the $34$ functionals has absolute value $3.3017\ldots\times10^{-15}$, enclosed in ball arithmetic, and a $1760\times1760$ submatrix of $\Fmap(p_0)$ is shown to be nonsingular by reduction modulo a prime at a root of the quintic, which proves a nonzero minor over $\mathbb K$ that is also nonzero in the real embedding. Both properties persist near $p_0$. Hence $\operatorname{rank}\Fmap(p)=1760$, the $34$ functionals span the left kernel of $\Fmap(p)$, and a vector lies in the image of $\Fmap(p)$ if and only if all $34$ functionals vanish on it.

\subsection{The orientation selector}\label{app:stab-selector}

Suppose $e_A(p)\le e_B(p)$. The two $B$ directors $(\pm U',0,-V')$ lie in the $xz$ plane, and $t_*=V'^2$ equals $V^2=0.64618649\ldots$ at $p_0$, so $1/3<t_*<2/3$ near $p_0$. Put
\[
 a_*=t_*(2-3t_*),\qquad b_*=(1-t_*)(3t_*-1),\qquad
 q(n)=a_*(n_x^2n_z)^2+b_*(n_xn_z^2)^2,
\]
a sum of squares of degree six with positive coefficients. On the unit circle of the $xz$ plane, with $t=n_z^2$,
\[
 q=h(t)=t(1-t)\bigl[a_*(1-t)+b_*t\bigr],\qquad h(t_*)=t_*^2(1-t_*)^2>0,\qquad h'(t_*)=0.
\]
The value and the gradient of $q$ vanish wherever $n_xn_z=0$, which holds at every $A$ director and at the $B$ directors $(\pm Q',P',0)$. At a $B$ director $(\pm U',0,-V')$, the tangent derivative towards $e_y$ vanishes because $q$ is even in $n_y$, and the other one vanishes because $h'(t_*)=0$. Let $\bar q$ be the average of $q$ over the four sites of $\{0,1\}^2$. Its torus average is $0$ on the continued $A$ stripe and $h(t_*)/2$ on the continued $B$ stripe, whose sites lie in the $xz$ plane for half of the labels. Put
\[
 \omega(p)=\frac{2(e_B-e_A)}{h(t_*)}\ge0,\qquad y(p)=\kappa\bigl(f_p-e_A-\omega\bar q\bigr).
\]
The two averaging functionals vanish on $y(p)$, since the torus average of $f_p$ over a continued stripe is its energy density and $\bar q$ averages to $0$ and $h(t_*)/2$. The thirty-two derivative functionals vanish on $y(p)$, since the continued stripes are stationary and the tangent derivatives of $q$ vanish at them. Hence $y(p)\in\operatorname{im}\Fmap(p)$.

\subsection{Proof of Theorem~\ref{thm:stability}}\label{app:stab-proof}

Let $\xi_0$ be the base certificate, so that $\Fmap(p_0)\xi_0=\kappa(f_{p_0}-r_0)=y(p_0)$. Choose rows $I$ and columns $J$ of an invertible $1760\times1760$ minor of $\Fmap(p_0)$, keep the coordinates of $\xi$ outside $J$ at their values in $\xi_0$, and solve
\[
 \Fmap_{I,J}(p)\,\xi_J(p)=y_I(p)-\Fmap_{I,J^c}(p)\,\xi_{0,J^c}.
\]
Since $\operatorname{rank}\Fmap(p)=1760$ and $y(p)\in\operatorname{im}\Fmap(p)$, the remaining rows hold as well, so $\Fmap(p)\xi(p)=y(p)$. The solution is analytic in $p$ and equals $\xi_0$ at $p_0$. Every $X_b$ in $\xi_0$ is positive definite, so the matrices $X_b(p)$ remain positive definite near $p_0$. Thus
\[
 \kappa\Bigl(f_p-e_A-\omega\bar q-\sum_b v_b^{\mathsf T}N_b(p)X_b(p)N_b(p)^{\mathsf T}v_b-\sum_l\lambda_l(p)m_l(\lVert n_{w_l}\rVert^2-1)\Bigr)=0
\]
where $l$ runs over the 910 sphere columns, with $\omega\ge0$, and every  feasible degree-six window functional satisfies $\mathcal L(f_p)\ge e_A$, as in the proof of Theorem~\ref{thm:ground}. If $e_B(p)<e_A(p)$, interchange the roles of $A$ and $B$; in $q$ the coordinates $n_x$ and $n_y$ are then interchanged and $t_*=V^2$. On a common neighborhood of $p_0$ this gives $\rho^{\mathrm{open}}_{6,\{0,1\}^2}(p)\ge\min\{e_A(p),e_B(p)\}$. \qed

The base minors and the rank certificate are those of the verification of the base certificate in the replication package. A separate program there checks the identities of Sections~\ref{app:stab-branches}--\ref{app:stab-selector} symbolically and encloses the Hessian at $p_0$.

\section*{Statements and Declarations}

\paragraph{Funding}
A.Z. acknowledges graduate scholarship and research support through McMaster University. Research at Perimeter Institute is supported in part by the Government of Canada through the Department of Innovation, Science and Economic Development and by the Province of Ontario through the Ministry of Colleges, Universities, Research Excellence and Security.

\paragraph{Competing interests}
The authors have no relevant financial or non-financial interests to disclose.

\paragraph{Author contributions}
Ye Zhou: Conceptualization, Methodology, Formal analysis, Investigation, Writing -- original draft. Daniel Keren: Methodology, Formal analysis, Software, Validation, Writing -- original draft. Alan Zhang: Methodology, Formal analysis, Software, Validation, Writing -- original draft, Writing -- review and editing.

\paragraph{Data availability}
The certificates, the verification programs, and the data and scripts used for the figures and tables are available in the replication package that accompanies this article.

\paragraph{Use of generative AI}
Generative AI tools (specifically Anthropic Claude and OpenAI Codex) were used to assist in developing numerical code, verifying some of the derivations, surveying literature, and editing the manuscript for clarity. The authors independently verified all derivations, numerical results, citations, and conclusions, and take full responsibility for the content of this work.

\bibliography{reference}

\end{document}